%% file: main.tex
\ifdefined\pdfminorversion\pdfminorversion=7\relax\fi
\documentclass{aastex702}
\usepackage{booktabs}
\definecolor{sea}{rgb}{0.0,0.31,0.35}
\hypersetup{colorlinks=true,urlcolor=sea,citecolor=sea,linkcolor=sea,pdftitle={The Rapidly Variable Sky. I. An All-sky Catalog of 578 Sources and Fields},pdfauthor={Xinghang Yu et al.}}
\shorttitle{The Rapidly Variable Sky. I.}
\shortauthors{Yu et al.}
\begin{document}\raggedbottom
\setlength{\textfloatsep}{13pt plus 3pt minus 3pt}
\title{The Rapidly Variable Sky. I. An All-sky Catalog of 578 Sources and Fields}
\author[orcid=0009-0000-4773-6574,gname=Xinghang,sname=Yu]{Xinghang Yu}
\affiliation{School of Computer Science and Technology, Tianjin University, 135 Yaguan Road, Haihe Education Park, Tianjin 300350, People's Republic of China}
\email{yuxinghang@tju.edu.cn}
\author[orcid=0000-0003-2416-4547,gname=Ce,sname=Yu]{Ce Yu}
\affiliation{School of Computer Science and Technology, Tianjin University, 135 Yaguan Road, Haihe Education Park, Tianjin 300350, People's Republic of China}
\email{yuce@tju.edu.cn}
\author[orcid=0009-0003-3543-4861,gname=Jiayi,sname=Ma]{Jiayi Ma}
\affiliation{School of Artificial Intelligence, Tianjin University, 135 Yaguan Road, Haihe Education Park, Tianjin 300350, People's Republic of China}
\email{3073441502@qq.com}
\author[orcid=0009-0009-3666-6967,gname=Ranchi,sname=Wang]{Ranchi Wang}
\affiliation{School of Computer Science and Technology, Tianjin University, 135 Yaguan Road, Haihe Education Park, Tianjin 300350, People's Republic of China}
\email{wangranc@163.com}
\correspondingauthor{Bin Yang}
\author[orcid=0000-0002-3783-2228,gname=Bin,sname=Yang]{Bin Yang}
\affiliation{School of Computer Science and Technology, Tianjin University, 135 Yaguan Road, Haihe Education Park, Tianjin 300350, People's Republic of China}
\email[show]{yangbincic@tju.edu.cn}

\begin{abstract}
Sub-hour variability in white dwarfs, hot subdwarfs, and compact binaries reveals how evolved stars pulsate, spin, and interact on short timescales. Yet the sub-hour sky remains largely unexplored, as general variability searches in Gaia Data Release 4 (Gaia DR4) stop at 57.6 minutes and blind high-frequency searches across billions of light curves are computationally expensive. We search Gaia DR4 epoch photometry for periods ranging from 0.7 minutes to 48 hours using GPU-accelerated generalized Lomb--Scargle periodograms, supplemented by high-cadence photometry from the DECam Rogue Earths and Mars Survey Data Release 1 (DREAMS DR1). We also conduct a multiband search for photometric excursions without requiring periodicity. Our blind Gaia searches recover periods or half-periods across diverse published sub-hour variables, including blue large-amplitude pulsators, pulsating hot subdwarfs, ZZ Ceti white dwarfs, and compact binaries. After screening out known duplicates while retaining selected benchmarks and targets for period reassessment, we present a vetted all-sky catalog of 578 sources and fields, comprising 501 period candidates, 65 photometric excursion sources, and 12 cases of complex or ambiguous variability. Among the 501 period candidates, 418 have periods below one hour and 393 have no earlier matching period in our review. We rigorously validate the catalog through chronological subset prediction, archival cross-checks, and real-cadence signal injections. Highlights include a 115.67~s pulsator candidate, a 55.18-minute blue large-amplitude pulsator candidate, two remarkably similar eclipsing systems, and 12 period reassessments. Three machine-readable tables provide a foundation for systematic spectroscopic and high-speed photometric follow-up.
\end{abstract}


\section{Introduction}\label{sec:intro}
Rapid photometric variability on timescales of minutes to hours directly probes late stages of stellar and binary evolution. Pulsations in white dwarfs, hot subdwarfs, and blue large-amplitude pulsators (BLAPs) constrain stellar interiors, mass-loss histories, and evolutionary contraction \citep{kilkenny1997,charpinet1997,winget2008,heber2016,piet17,kupfer}. On comparable timescales, rapid modulation traces strong magnetism and fast rotation in white dwarfs \citep{caiazzo2021}, while eclipses and timing variations in ultracompact binaries measure orbital decay driven by gravitational-wave radiation \citep{hermes2012,burdge2019nat,burdge2019}. Because these systems are rare and short-lived, systematic searches across large populations are essential for building unbiased samples and identifying targets for spectroscopic and high-speed follow-up.

Previous surveys have uncovered rapid variables primarily by targeting specific sky regions or preselected stellar classes. The Optical Gravitational Lensing Experiment (OGLE; \citealt{udalski2015}) searched hundreds of millions of light curves in the Galactic bulge, establishing BLAPs as a class and expanding the known sample \citep{piet17,bor25}, though its footprint is confined to dense southern fields. High-cadence Galactic-plane observations with the Zwicky Transient Facility (ZTF) revealed rapidly pulsating hot subdwarfs and ultracompact binaries in the northern sky \citep{burdge2020,kupfer2021}, while Transiting Exoplanet Survey Satellite (TESS) searches identified dozens of short-period hot-subdwarf pulsators across wide fields \citep{baran2024} but face pixel crowding near the Galactic plane. Gaia overcomes these footprint and crowding limits by observing both hemispheres in a single photometric system over multiple years \citep{gaia,dr3,eyer2023}. Even sparse observations can constrain minute-scale periods when phase coherence is preserved, as demonstrated by \citet{steen2024}, who identified 105 periodic white-dwarf candidates from 256.2~s to 9.5~days in Gaia Data Release 3 photometry verified with ZTF, TESS, or another Gaia passband, though that search relied on a preselected white-dwarf sample.

\begin{figure}[!b]
\centering\includegraphics[width=.98\linewidth]{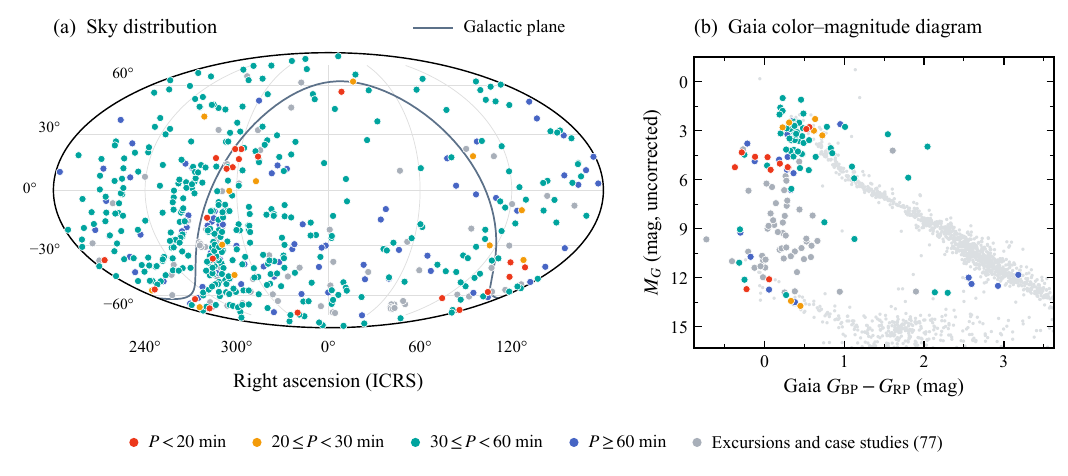}
\caption{(a) ICRS positions of all 578 entries. Right ascension increases to the right from $0^\circ$ at the center. The curve marks the Galactic plane. Colors indicate the periods of 501 candidates. Gray circles mark 65 photometric excursion sources and 12 cases of complex or ambiguous variability. (b) Gaia DR3 colors and absolute magnitudes without extinction correction for 154 entries with $\varpi/\sigma_\varpi>3$ (100 period candidates, 49 excursions, and five cases). Small pale gray points show the 100~pc comparison sample.}\label{fig:skycmd}
\end{figure}

Extending rapid-variability searches across the entire sky without prior stellar classification faces practical limitations in both cadence and computation. In Gaia Data Release 4 (Gaia DR4), the general photometric period search stops at 25~cycles~day$^{-1}$ (57.6~minutes), while the dedicated short-timescale pipeline first preselects sources by brightness variations across time lags \citep{roelens2017,roelens2018} and combines per-CCD $G$ measurements across transits to search periods between 20~minutes and one day, distinct from single-transit intra-transit slope tests.\footnote{Gaia DR4 documentation, \href{https://gea.esac.esa.int/archive/documentation/GDR4/Data_analysis/chap_cu7var/sec_cu7var_global/ssec_cu7var_global_processing.html}{Section~15.2.3} and \href{https://gea.esac.esa.int/archive/documentation/GDR4/Data_analysis/chap_cu7var/sec_cu7var_sts/ssec_cu7var_sts_processing.html}{Section~15.15.4}.} Pushing blind period searches below 20~minutes across billions of light curves is computationally expensive because resolving narrow frequency peaks over a multiyear baseline requires densely sampled frequency grids. Furthermore, sparse irregular sampling generates aliases that rival true peaks \citep{vanderplas2018}, two similar eclipses or ellipsoidal minima per orbit can shift the strongest sinusoidal peak to half the orbital period, and brief deep eclipses \citep{kupfer2021} or outbursts \citep{szkody2020} may be sampled too infrequently to yield any reliable period. To overcome these drawbacks, we combine two complementary channels: first, graphics-processing-unit (GPU)-accelerated generalized Lomb--Scargle searches \citep{lomb,scargle,zk} of Gaia DR4 epoch photometry from 0.7~minutes to 48~hours (spanning beyond one hour to diagnose half-period harmonics), supplemented in crowded Galactic fields by high-cadence light curves from the Dark Energy Camera (DECam) Rogue Earths and Mars Survey Data Release 1 (DREAMS DR1; \citealt{dreams}); second, an independent period-free multiband search for simultaneous brightenings and fadings across Gaia $G$, $G_{\rm BP}$, and $G_{\rm RP}$. Figure~\ref{fig:skycmd} shows the sky distribution of the resulting sample.

Because sparse-cadence periodograms frequently produce spurious peaks, rigorous multi-layer validation is central to producing a reliable catalog. We test candidates through blind chronological subset prediction without phase adjustments, independent archival period cross-checks with ZTF and TESS photometry where available (supplemented by a fixed-period SkyMapper phase check for one target), and real-cadence synthetic signal injections that quantify search-stage sensitivity by amplitude and waveform. Among 226 published comparison objects outside the catalog, 178 matched a published period and 23 matched half that period, while 25 fell outside our 0.1\% tolerance; this comparison sample includes targeted reanalyses and objects observed in the same surveys as the published studies (Section~\ref{sec:periodcheck}). After removing known duplicates while retaining selected benchmarks and period-reassessment targets, we deliver a vetted all-sky catalog of 578 sources and fields spanning periodic candidates (including 18 of 21 sub-20-minute candidates with no earlier matching period in our review), multiband photometric excursions, and complex or ambiguous variable cases.

The paper is organized as follows. Section~\ref{sec:data} describes the photometric data and reference archives, and Section~\ref{sec:method} defines our search, validation, excursion, and injection procedures. Section~\ref{sec:cat} presents the screening funnel and the 578-source catalog, Section~\ref{sec:verify} reports internal validation, archival survey agreement, transit-averaging attenuation, search sensitivity, and cross-catalog novelty, Section~\ref{sec:cases} examines standout systems and 12 period reassessments, and Section~\ref{sec:end} summarizes follow-up priorities.

\section{Observations and Photometric Data}\label{sec:data}
The 33,470 Gaia DR4 epoch-photometry files contain $2.75\times10^9$ light-curve records (7.075~TB). We require positive finite fluxes and errors and preselect by visit count, color, and scatter relative to noise. For period validation we sort transit-averaged $G$ measurements chronologically, require flux signal-to-noise $S>3$, and adopt $\sigma_m=2.5/(\ln 10\,S)$. Excursion tests use $G$, $G_{\rm BP}$, and $G_{\rm RP}$ (Section~\ref{sec:events}).

DREAMS DR1 \citep{dreams} covers $5~\mathrm{deg}^2$ toward the Galactic center ($5.94\times10^7$ sources, 3,904 tiles, 7,808 files, 2.651~TB). Combined with Gaia, the archives total 9.726~TB. We searched 7,572,841 preselected difference light curves (960,519 in $r$ and 6,612,322 in $z$, counting bands separately). We check $z$ periods independently in $r$ and flag unresolved fields at their extraction coordinates when neighbors share a signal.

We test periods against ZTF \citep{ztf,masci} and TESS \citep{ricker}, using SkyMapper DR4 \citep{onken2024} only for a fixed-period phase check on P435. To identify prior reports, we check Gaia, OGLE, published sub-hour catalogs, and the International Variable Star Index \citep[VSX;][]{vsx} from HEASARC\footnote{\url{https://heasarc.gsfc.nasa.gov/W3Browse/star-catalog/aavsovsx.html}} (2026 October 18, 10,305,140 records). Excursion counterparts come from the first eROSITA all-sky survey (eRASS1) \citep{merloni2024}, the second ROSAT all-sky survey (2RXS) \citep{boller2016}, and the Open Cataclysmic Variable Catalog\footnote{\url{https://depts.washington.edu/catvar/}}.

\section{Search, Validation, and Selection Methodology}\label{sec:method}
\subsection{Multi-channel Period Search and Parameter Fitting}
Overlapping Gaia searches span 0.7~minutes to 48~hours. For Gaia magnitudes or DREAMS difference fluxes $y_i$, the generalized Lomb--Scargle model \citep{lomb,scargle,zk,vanderplas2018} is
\begin{equation}
 m(t_i,f)=c+a\cos[2\pi f(t_i-t_0)]+b\sin[2\pi f(t_i-t_0)],
 \label{eq:model}
\end{equation}
with common epoch $t_0$. Weighted least squares ($w_i=\sigma_i^{-2}$) gives $a,b,c$ and power
\begin{equation}
 \mathcal{P}(f)=1-\frac{\sum_i w_i[y_i-m(t_i,f)]^2}
 {\sum_i w_i(y_i-\bar y_w)^2},
\end{equation}
relative to the weighted mean $\bar y_w$.

We re-search trials and subsets over 0.03--800~day$^{-1}$ (to 2100 for trials above 720), with spacing $\leq1/(4T)$ over span $T$ and Astropy peak refinement \citep{astropy}. We skip training sets with $N<10$ or $T<0.1T_{\rm full}$. In a separate search, unweighted tests for the ultrafast and excursion batch use transits with $S>0$ and at least five $G$ measurements, refining six separated peaks from $\sim1/T$ in steps of $1/(5T)$ up to 2100, 100, or 30~day$^{-1}$ for sub-two-minute, longer, or excursion trials, respectively.

For each Gaia $G$ trial, the four-parameter weighted nonlinear fit at $f_{\rm ref}$ gives peak-to-peak amplitude $2\sqrt{a^2+b^2}$. We scale local covariance-based period and amplitude errors by $\sqrt{\max(1,\chi^2_\nu)}$ \citep{montgomery1999,vanderplas2018}. These exclude alias uncertainty. DREAMS difference fluxes lack a direct magnitude scale.

\subsection{Chronological Subset Validation and External Survey Criteria}\label{sec:validate}
We fit Equation~(\ref{eq:model}) on epochs $A$ and predict $B$ without adjusting phase or offset. The gain
\begin{equation}
 Q_{A\rightarrow B}=1-
 \frac{\sum_{i\in B}w_i[y_i-m_A(t_i,f_A)]^2}
 {\sum_{i\in B}w_i(y_i-\bar y_{w,A})^2},
 \label{eq:gain}
\end{equation}
compares the prediction with the training mean $\bar y_{w,A}$. Positive values favor periodicity.

Internal validation (\texttt{Pass}=1) requires a blind peak within $1/T$ of $f_{\rm ref}$, $\mathcal P(f_{\rm ref})\geq0.50$ ($\geq0.45$ after removing the two points farthest from the median), and half-series phases within 0.10 cycle (shorter circular distance, first $\lfloor N/2\rfloor$ visits versus remainder). All four leave-one-quarter-out predictions at fixed frequency must give $Q>0$. In blind re-searches of each half and each quarter omission, the training set must yield $|f_A-f_{\rm ref}|T_A\leq1$ and predict the omitted epochs with $Q>0$. All six tests must be evaluable.

With an archival period match, \texttt{Ext} requires full and clipped peak recovery, the same power and phase limits, positive gains in at least three of four and four of five fixed-frequency folds, and at least three successful blind splits. Under the same peak, power, and phase cuts, \texttt{Supp} requires all fixed folds, $\geq5/6$ blind splits, and at least two successful alternating tests (visit groups separated by $>0.5$~day or 30-day blocks, exchanging odd and even sets both ways). Alternating tests use the same frequency and gain limits. These splits overlap. For \texttt{Harm}, we add a second harmonic when training Bayesian information criterion (BIC) decreases by $>6$, requiring six blind successes while retaining the sinusoidal \texttt{Pass}=0.

External peaks must agree within one cycle over the shorter baseline (one sector for TESS), survive clipping the largest 1\% of outliers (minimum two), and meet nominal false-alarm probability $<0.001$ (Baluev approximation for baseline grade C). ZTF uses the best-sampled source within $1\farcs5$ ($\geq30$ epochs, $\geq10$ days and ten daily groups), including joint fits where needed. TESS pixel or \texttt{PDCSAP\_FLUX} peaks must reach 16 times local median power (grade C uses $3/T<|\Delta f|<10$~day$^{-1}$ with $>12$ grid points), recur in two sectors or both halves of one, and pass pixel localization and manual checks for blends and unresolved frequencies.

\subsection{Photometric Excursion Criteria and Synthetic Injection Design}\label{sec:events}
Excursions require $S>0$ and at least five contributing $G$ measurements per transit. Relative to the median, fades exceed $\max(0.12,4\sigma_G)$ mag and rises exceed 1.5~mag. Each supporting color needs at least eight usable visits and a simultaneous same-direction shift exceeding $\max(0.05,2\sigma_{\rm band})$ mag. Gaps $>10$ days separate groups. E1 requires two or more groups and a three-band visit. Otherwise E2 requires at least two groups with color support on one visit, at least two qualifying $G$ visits including one three-band detection, or at least three groups with a maximum departure $\geq0.30$~mag.

Reassigned eclipse trials require the last condition and a discrepant full-series peak. In the supplementary search, fades must exceed $5\times1.4826\,\mathrm{MAD}$ in $G$, initially form at least two groups $>1$ day apart, include a three-band detection, lack comparable rises, and coincide with fading in $\leq10\%$ of neighbors. Final counts use ten-day grouping.

We injected 8,640 signals at six peak-to-peak amplitudes (3--500~mmag) into 3,936 Gaia light curves ($G=12$--21, 20--174 visits), preserving times and errors without intra-transit smearing. We tested sinusoids, sawtooths, two modes (specified amplitude for the primary, 60\% of that for the secondary), unequal double peaks, and rectangular eclipses (5\% duty cycle). Gaussian and time-permuted controls share 1,668 templates.

\section{The 578-Source Catalog}\label{sec:cat}
\subsection{Multi-channel Screening and Vetting}
All-sky, compact-star, Galactic-plane, southern, narrow-eclipse, excursion, and DREAMS selections overlap. Table~\ref{tab:checks}, Note~6, distinguishes input records from preselected curves and review lists. We checked scan harmonics, aliases, crowding, and prior reports (Section~\ref{sec:periodcheck}).

Four batches supplied 752 records. Counting control P001 once leaves 751 distinct entries, of which we excluded 173. Of 512 baseline trials, 14 failed archival checks using ZTF, DREAMS, and 85 TESS sectors (five unrecovered below seven minutes, four unstable, three ambiguous, one 200~s cadence alias, one crowded DREAMS field) and 13 failed final vetting. These 27 exclusions comprised 21 grade C, three grade D, and three grade E trials. We set aside three additional multiperiodic cases for separate study and retained 464 periods, seven excursions, and 11 case studies.

The second batch (four ultrafast, 17 longer, 54 excursion trials) contributed 16 periods and 51 excursions after excluding the repeated P001 control and seven failures, including three ultrafast trials missing both halves. Of 157 entries in the third batch (72 periodic, 86 dimming, sharing E018), we excluded 136, including three known high-amplitude $\delta$ Scuti matches within $0\farcs13$ and two cases withheld for separate study. The third batch added 13 periods, seven excursions (E021 and E020 include quality-flagged charge-coupled device (CCD) transits), and one case study (C007). The 13 include ten internal successes, two with external support (P419 and P484), and one supplementary candidate (P481). All eight final additions qualify for \texttt{Ext} via ZTF blind peaks. TESS supports P228 (restricted search) and P189 (broad search).

The four batches contribute $482+67+21+8=578$ entries (Table~\ref{tab:catalog}).

\input{table1}

\subsection{Catalog Organization, Evidence Tiers, and Sky Distribution}
Tables~\ref{tab:catalog}--\ref{tab:series} share IDs for period candidates (P), excursion sources (E), and case studies (C). Only P IDs have adopted periods. The machine-readable version of Table~\ref{tab:checks} summarizes the evidence and suggests a follow-up test for each of the 578 entries.

For each of the 501 period candidates, Table~\ref{tab:checks} lists how many tests we could perform and how many passed under each sampling scheme. We could run all 10 tests for 500 candidates. Only P075 lacked sufficient coverage for one half-series test. Of the 392 candidates that met the internal validation criteria in Section~\ref{sec:validate}, 307 also passed all four alternating tests, recovering the period and predicting the held-out data in all 10 splits (two half-series, four leave-one-quarter-out, and four alternating).

Table~\ref{tab:checks} also gives diagnostic periods (\texttt{Pdiag}) for seven excursion sources and 12 case studies. The 520 fits use Gaia $G$ (517) or DREAMS $z$ (C005, C009, C011). The 128 entries with \texttt{Pass}=0 comprise 109 period candidates and all 19 diagnostic trials. The remaining 58 excursion sources have no period trial.

The 470 core periods comprise 71 \texttt{Gold} (internal validation plus survey or VSX support), 321 \texttt{Int} (internal only), and 78 \texttt{Ext} (survey support with incomplete internal recovery). Supplementary periods comprise 30 \texttt{Supp} and one \texttt{Harm}. Excursions split into E1/E2 (50/15), cases into \texttt{Spec}/\texttt{Fld} (6/6). Independently, \texttt{Group} marks 70 highlights, 496 main entries, and 12 reassessments covering eight Gaia periods, TESS \citep{gootkin}, VSX, a rejected period for P495 in the \dataset[Zenodo C012 data set]{\doi{10.5281/zenodo.25558495}}, and a ZTF peak (P426).

Figure~\ref{fig:skycmd} shows candidates along and between the white-dwarf and main sequences and near the hot subdwarfs.

\input{table2}

\section{Catalog Validation, Sensitivity, and Cross-identifications}\label{sec:verify}
\subsection{Internal Subset Recovery and Archival Survey Confirmation}\label{sec:external}
Baseline failures involved the full peak (15 D), fixed checks (eight E), halves (117 C), or quarters (three B). Grade C includes 75 recovering one half, 19 neither, and 23 both with negative predictive gain in one or both directions. Internal validation succeeded for 369 grade A trials, 13 new periods in batch two, and ten in batch three (392 total, 115.67~s--251.94~minutes). All 501 periods match full-series blind peaks (maximum $|\Delta f|T=0.11153$). For P409 (58.96103~minutes), a second harmonic raised earliest-quarter $Q$ from $-0.044$ to 0.232, allowing all six splits to pass.

Of the 117 grade C trials, 73 had ZTF coverage and 92 had TESS coverage. Of 16 automated TESS matches, we rejected P320 (unresolved discrepant ZTF peaks) and P261 (offsets 1.89 and 1.74 pixels in Sectors 92 and 94). We recovered 64/117 periods (54.7\%, or 58.2\% of 110 with coverage): 50 by ZTF alone (three joint fits), seven by TESS alone, seven by both. The rest were inconclusive (12), unmatched (34), or uncovered (seven). Later ZTF matches P479 and P496 brought retained grade C entries to 66 \texttt{Ext}, 26 \texttt{Supp}, and four \texttt{Fld}, including all 64 initial matches.

\begin{figure}[!htbp]
\centering\includegraphics[width=.98\linewidth]{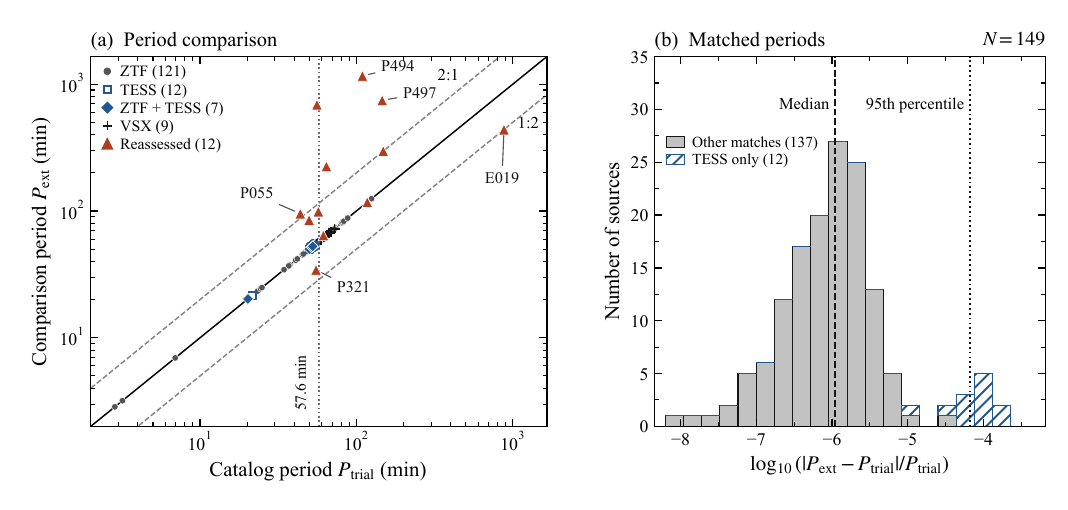}
\caption{(a) 121 ZTF-only, 12 TESS-only, seven dual-survey and nine VSX matches plus 12 reassessments (P321 twice). Lines mark equality, factor-two harmonics, and 57.6~minutes. (b) Fractional offsets for 149 matches, taking medians within and then across filters or sectors. Each joint fit contributes one period.}\label{fig:verify}
\end{figure}

Table~\ref{tab:series} gives 260 qualifying measurements for 140 entries (255 individual series and five joint ZTF fits for P479, P496, P248, P235, and P466) and 10 diagnostic tests for P497. Including nine VSX controls, 149 matches have median fractional offset $1.10\times10^{-6}$ (95th percentile $6.61\times10^{-5}$). Single-sector TESS resolution broadens the tail (Figure~\ref{fig:verify}).

\input{table3}

\subsection{Sub-hour Period Distribution, Transit-averaging Attenuation, and Excursions}\label{sec:dist}
Of 501 candidates, 418, 401, and 15 have periods below 60, 57.6, and 10~minutes, respectively (332, 320, and nine of 392 internal successes). Across 517 Gaia fits the median peak-to-peak amplitude is 0.105~mag (0.005--1.238) and median formal period error $2.9\times10^{-5}$~minutes.

\begin{figure}[!htbp]
\centering\includegraphics[width=.98\linewidth]{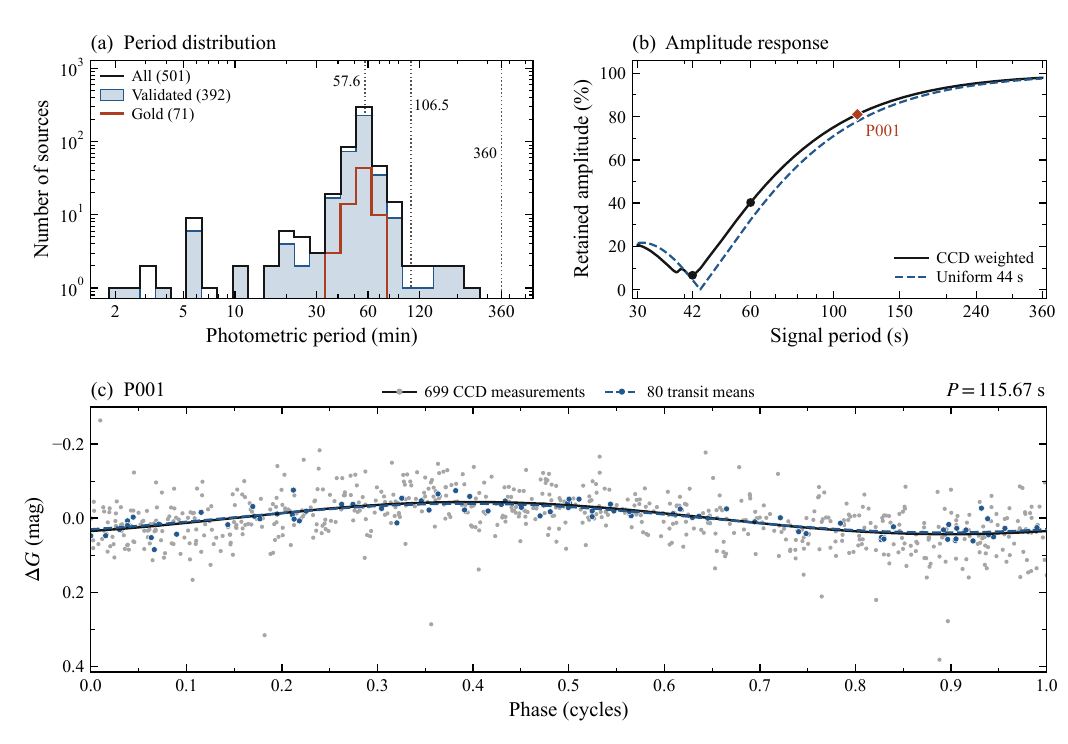}
\caption{(a) Periods of all 501 candidates, the 392 that passed internal validation, and the 71 \texttt{Gold} entries. Vertical lines mark the 57.6~minute search cutoff, 106.5~minute field-of-view separation, and 360~minute spin period. (b) Amplitude retained for P001 with CCD weighting and with uniform integration over 44~s. (c) The 699 CCD measurements and 80 transit means folded at 115.67~s, with a separate sinusoidal fit for each series.}\label{fig:smear}
\end{figure}

Averaging up to nine Astrometric Field (AF) CCD measurements over $\sim44$~s attenuates rapid oscillations (Figure~\ref{fig:smear}). For P001's 699 measurements in 80 transits (median span 38.87~s), inverse-variance weighting predicts 7\%, 40\%, and 81\% amplitude retention at 42, 60, and 115.67~s, respectively. Uniform 44~s integration predicts 77.8\% at 115.67~s. Individual CCDs recover this period with 0.0871~mag amplitude versus 0.0781~mag for transit means (ratio 0.90).

Of 805 qualifying visits, 423 show simultaneous shifts in all three bands. We count 59 fading and six brightening sources (699 and 106 visits, respectively, including 336 and 87 three-band detections). Of 54 sources with three-band detections, four E2 sources have one group. Requiring $S>3$ in $G$ preserves every tier. Applying it in all bands leaves 381 three-band detections and moves only E034 and E041 from E1 to E2. E013's 11 three-band fades span nine groups without narrow eclipses at 126.63~minutes. E017's six fades deeper than 0.30~mag occupy 0.080 cycle at 833.41~minutes with no intervening normal visits, versus nine at 416.69~minutes, favoring the longer period.

\subsection{Search Sensitivity by Waveform and Null Controls}\label{sec:comp}
In the original production 24--720~day$^{-1}$ channel, 1,006/8,640 injections passed preselection. Searching all injections recovered 2,922 (33.82\%) within $1/T$ of $2f$ for unequal double peaks or $f$ otherwise (2,225 at $f$ alone). Requiring both stages left 628 (7.27\%). Before selection, we tested the two control sets separately on the same observing templates. Of 1,668 Gaussian controls, ten passed preselection and one triggered the search. Of 1,668 permuted controls, 34 passed preselection and none triggered. No control passed both stages.

\begin{figure}[!htbp]
\centering\includegraphics[width=.98\linewidth]{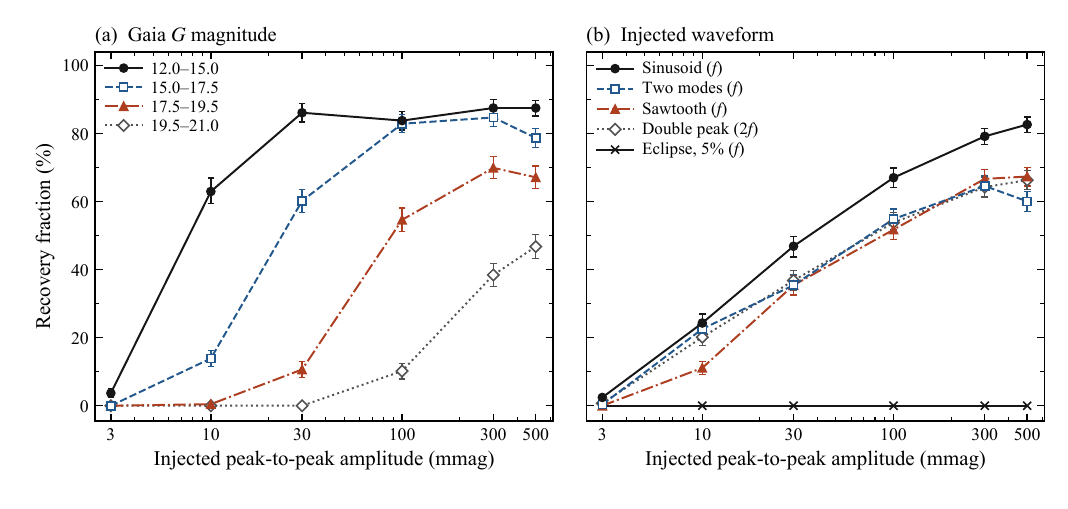}
\caption{Period recovery in the 2--60~minute search without transit smearing. (a) Sinusoids, sawtooths, and two-mode primaries grouped by magnitude (216 trials per point). (b) Recovery by waveform (288 trials per point), testing $2f$ for unequal double peaks and $f$ otherwise. Error bars span the 16th--84th percentiles of 4,000 bootstrap resamples grouped by input light curve at each point.}\label{fig:comp}
\end{figure}

At 500~mmag, recovery per 288 trials was 238 (82.64\%) for sinusoids, 173 for two-mode primaries, 194 for sawtooths, and zero for narrow eclipses (Figure~\ref{fig:comp}). For the first three combined, recovery declined across magnitude bins from 87.50\% to 78.70\%, 67.13\%, and 46.76\%. For unequal double peaks, 299/1,728 trials (42 at 500~mmag) placed $2f$ above the limit. Thus 500~mmag recovery was 191/288 overall and 191/246 (77.64\%) in band. These rates characterize this search stage and template set only.

\subsection{Cross-identifications and Catalog Novelty}\label{sec:cross}
For 510 entries with Gaia proper motions we adopted the smaller VSX separation before or after propagation to epoch 2000.0. When no match lay within $1''$, we reported the nearest neighbor within $10''$. Of 578 entries, 529 (91.5\%) lack matches within $1''$. The 49 matches include 29 adopted periods, four diagnostic trials, and 16 without trials. Among the 33 adopted or diagnostic periods, 22 lack VSX periods and nine agree within 0.1\% and 0.5 cycle drift. None of the nine shows a shared residual peak across halves after removing $f,2f$ (0.03--100~day$^{-1}$). For P498, odd harmonics at 296.932~minutes (VSX) raise BIC by 11--21 in Gaia and ZTF, showing no significant alternating-minimum asymmetry. Section~\ref{sec:periods} discusses P497.

Among 58 primary excursions, five match eRASS1 within $5''$. E012 also matches 2RXS ($10\farcs31$, search radius $30''$) and E065 lies $1\farcs33$ from ASASSN-22io (catalog radius $10''$).

P122 and P278 match \dataset[SearchChev]{\doi{10.5281/zenodo.24867256}}, P432 matches OGLE-BLG-DSCT-16618 ($0\farcs08$, 0.01~s), and P054 has a known primary. P026 (OW~J0741$-$2948) counts as known because 22.332185~minutes approaches half its 44.66279-minute orbit \citep{kupfer2017,burdge2026}. We checked Gaia variability features, the literature, public observing reports, and Zenodo records. Excluding our own reports, we found no prior matching period for 393 candidates (387 core, six supplementary, 354 sub-hour). Of these, 54 pass internally with archival survey support (\texttt{ReviewP}=1). For 62 entries the search for prior reports remains incomplete or ambiguous (\texttt{Open}). The 46 prior records comprise 17 \texttt{Match}, 14 \texttt{Earlier}, ten \texttt{Review}, three \texttt{Other}, one \texttt{Phot}, and one \texttt{Class}.

\subsection{Period Comparisons with Published Variables}\label{sec:periodcheck}
We compared our periods with published values for 226 variables outside the catalog. Of 164 Gaia search results, 135 matched the published period, six matched half of it, and 23 matched neither. The remaining 62 comparisons comprise 60 Gaia and two DREAMS reanalyses. Some analyses targeted known sources or used the same observations as the published studies, so the counts do not measure completeness. Table~\ref{tab:recovered} shows seven examples.

\input{table4}

Of 53 OGLE BLAPs \citep{piet17,bor23a,bor23b,piet2025,bor25}, 49 match a published mode, including 46 in eight saved Gaia lists. For OGLE-BLAP-148 we use the 7.5057-minute mode of \citet{ma2026} (shared DREAMS data). A subsequent weighted search (0.03--800~day$^{-1}$) of Gaia $G$ recovered 15.36859 and 9.79096~minutes for OGLE-BLAP-074 and -178, respectively (powers 0.898 and 0.718). Both fall outside the original 60--360~minute search, which returned 104.36 and 129.25~minutes, respectively. Weighted OGLE-IV $I$ searches over 0.5--240~day$^{-1}$ independently recover both.

For OGLE-BLAP-046, Gaia $G$ and OGLE-IV $I$ independently peak at 38.41703 and 38.41691~minutes. In a comparison of the 38.417- and 39.473-minute solutions, both Gaia halves favor the shorter period. At the catalog period Gaia power is only 0.007, versus 0.558 near 38.417~minutes. The OGLE peaks compete ($\mathcal P=0.375$ versus 0.364 after local refinement). Sampling the 38.41691-minute sinusoidal fit at the OGLE epochs produces an alias at 39.47288~minutes, close to the catalog value of 39.47293~minutes \citep[cf.][]{vanderplas2018}.

OGLE-BLAP-044 (reviewed separately) also shows a daily offset. Its 8.47132-minute peak agrees with the text of \citet{piet2025} but differs from the catalog's 8.42164~minutes. The original counts retain all four discrepancies.

\section{Discussion: Representative Systems and Period Reassessments}\label{sec:cases}
\subsection{Hot Pulsators and White-Dwarf Candidates}
\begin{figure}[!htbp]
\centering\includegraphics[width=.96\linewidth]{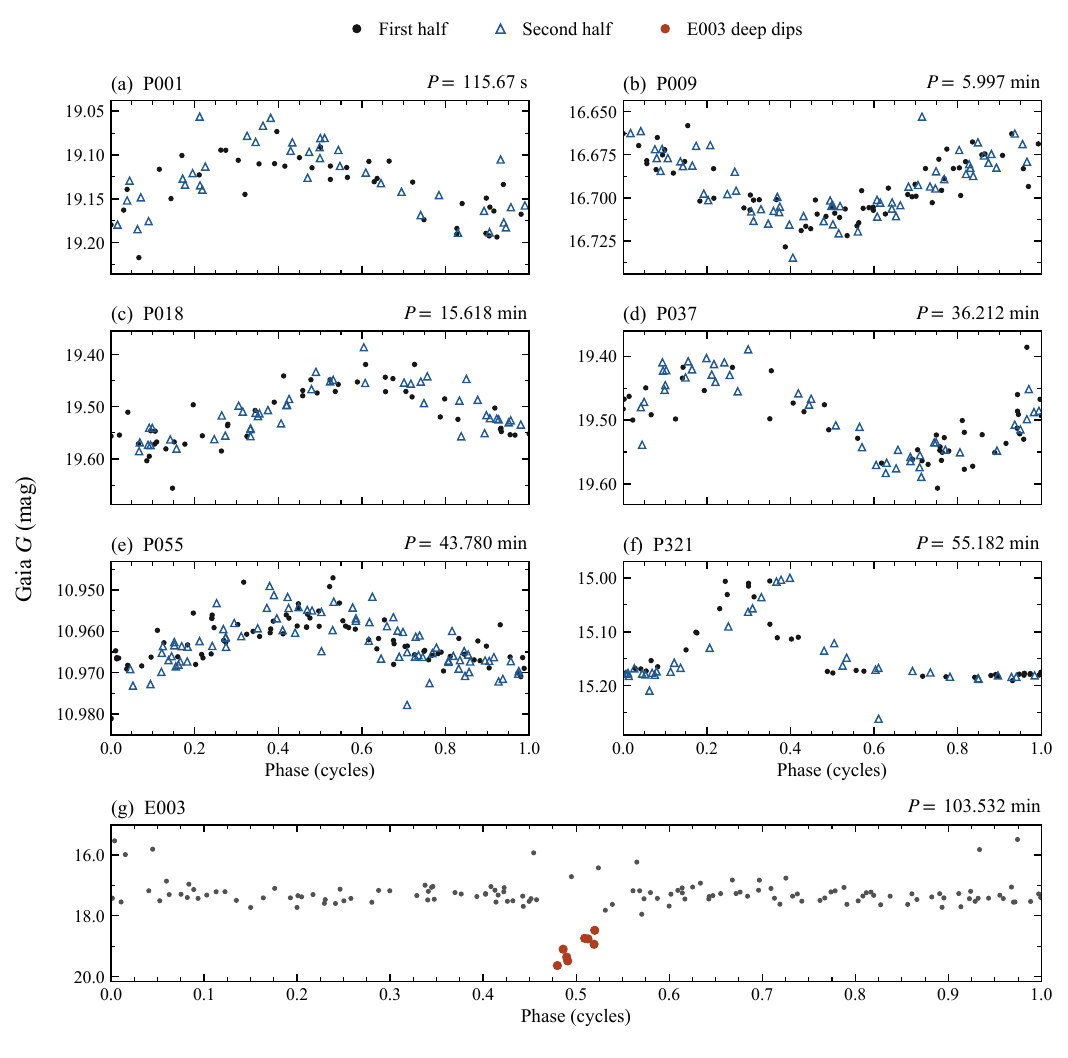}
\caption{Seven representative Gaia $G$ folded profiles (776 transits with $S>3$): pulsator candidates P001, P009, and P321; white-dwarf candidates P018 and P037; archival-alias example P055; and eclipsing system E003. Circles and triangles distinguish chronological halves at the adopted period in the first six panels. Red circles mark eight E003 deep dips ($G>18.0$, phase centered at 0.5).}\label{fig:gallery}
\end{figure}

The catalog highlights rare short-period pulsators and rapidly modulated white dwarfs that are poorly sampled by narrow-footprint surveys (Figure~\ref{fig:gallery}; full $G$ ranges and harmonic ratios $R_{21}$ below come from unweighted fundamental-plus-second-harmonic fits).

P001 (115.67~s; range 0.080~mag) pushes all-sky Gaia period discovery into the sub-two-minute regime, where only a small number of rapid compact pulsators are known (cf.\ the 119~s hot subdwarf SDSS J160043.6+074802.9; \citealt{woudt06}). Confirmed across both Gaia halves and individual AF CCD transits (Section~\ref{sec:dist}), it is a prime asteroseismic target for sub-20~s photometry to search for additional modes and H/He spectroscopy to determine its evolutionary class. P009 (359.85~s in Gaia and ZTF; range 0.043~mag, $R_{21}=0.075$) occupies the sparsely populated 200--475~s rapid hot-subdwarf pulsator regime \citep{kupfer}, offering an accessible target for time-resolved spectroscopy to test radial pulsation and constrain stripped-star evolution. P321 is a candidate blue large-amplitude pulsator (BLAP) at the long-period end of the 5--76~minute OGLE bulge distribution \citep{bor25} (beyond the original 20--40~minute sample of \citealt{piet17}), valuable for testing whether BLAPs share common properties outside dense bulge surveys. Its adopted 55.18165-minute period matches its independent Gaia blind peak (55.18177~minutes, differing by 0.0075~s or 0.112 resolution elements) and archival ZTF and TESS peaks (Table~\ref{tab:series}) rather than the 34.28-minute Gaia short-timescale feature, with a narrow, nearly symmetric maximum (half-maximum rise fraction 0.509; $R_{21}=0.545$, or 0.57 and 0.60 per half; two-harmonic range 0.163~mag; weighted single-sinusoid amplitude 0.1455~mag); resolved imaging and phase-resolved spectroscopy can localize the blended TESS host and confirm its BLAP nature.

Rapidly modulated white dwarfs directly probe fast rotation, strong magnetism, and post-merger angular-momentum evolution \citep{caiazzo2021,oliveira2024}. P018 (15.62~minutes, brighter during the predicted bright half in 17 of 19 TESS sectors) and P037 (36.21~minutes, Gaia halves agreeing to 0.0069~cycle) provide high-stability candidates for testing rapid spin or pulsation. P495 (117.41~minutes) is particularly diagnostic because ZTF $r$ leads $g$ by 0.423~cycle (nearly antiphase), a strong chromatic signature that simultaneous multiband photometry and circular polarimetry can exploit to distinguish magnetic spot rotation, half-period orbital modulation, or multi-spot geometry.

\subsection{Secondary Frequencies and Crowded Fields}
Secondary frequencies and crowded-field diagnostics identify candidate multimode pulsators or unresolved blends that require resolved follow-up. Subtracting the known 43.67734-minute primary sinusoid \citep{lin2026} separately in Gaia $G$, ZTF $g$, and ZTF $r$ uncovers a 48.49400-minute secondary peak in P054 that recurs across Gaia, both ZTF bands, both Gaia halves, and all four quarter tests; high-resolution photometry can test whether both frequencies arise from the same star. In the crowded Galactic-center field C004, independent DREAMS $z$ and $r$ searches recover 50.68473 and 50.68535 minutes; fitting nightly zero points at 50.681 minutes reduces leave-one-night-out squared errors by 43\% and 71\%, respectively, with resolved imaging needed to separate closely spaced aliases and neighbor contamination.

\subsection{Photometric Harmonics, Eclipsing Systems, and Candidate Groups}
Testing odd harmonics across passbands distinguishes photometric half-periods from true orbital cycles. In E019, folding ZTF photometry at 878.54 minutes (twice the Gaia classifier period) reveals minima differing by 0.191 mag in $g$ and 0.218 mag in $r$, favoring the doubled orbital cycle that also appears in Gaia's half-frequency feature. For E009 (MGAB-V3510), ZTF $r$ and TESS Sectors 71 and 72 favor 50.85--50.86 minutes over 0.4--72 day$^{-1}$ while ZTF $g$ peaks elsewhere; adding odd harmonics at 101.71 minutes lowers BIC by 36.6 in $r$ and 26.8 in Sector 72 but raises it by 12.4 in Sector 71.

\begin{figure}[!htbp]
\centering\includegraphics[width=.98\linewidth]{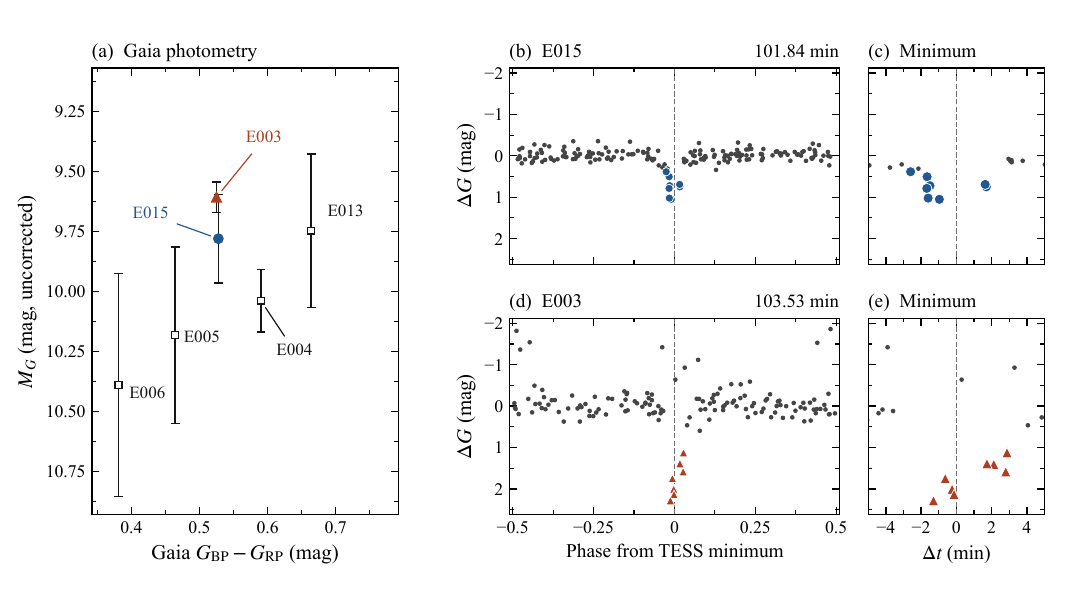}
\caption{(a) Gaia colors and absolute magnitudes without extinction correction for E015, E003, and four comparison sources. Error bars show first-order parallax uncertainties. (b, d) Gaia dips folded on independent TESS ephemerides without phase adjustment. (c, e) Ten-minute windows around the predicted minima. All eight E015 dips ($\Delta G>0.35$~mag) lie within 2.60 minutes of minimum and all eight E003 dips ($\Delta G\geq1.04$~mag) within 2.88 minutes.}\label{fig:pair}
\end{figure}

E015 and E003 form a striking near-twin pair between the white-dwarf and main sequences (Figure~\ref{fig:pair}). Their periods are 101.84 and 103.53 minutes, colors $G_{\rm BP}-G_{\rm RP}$ are 0.528 and 0.525 mag, and uncorrected $M_G$ values are 9.78 and 9.61 mag, respectively. Each shows eight deep Gaia dips aligned within 3 minutes of independent TESS ephemerides without phase adjustment, and in E003 the same minimum is deeper on 74 of 74 comparable TESS days across three sectors. Both sit along the cataclysmic-variable sequence \citep{pala2020,abrahams2022}, yet their maximum dip depths differ markedly (1.05 versus 2.28 mag), motivating spectroscopy to compare accretion-dominated versus detached eclipsing architectures.

Two additional empirical groupings stand out in the Gaia color--magnitude diagram: five blue candidates (P007, P008, P009, P010, and P011) cluster tightly at 5.91--6.06 minutes, $M_G=4.6$--5.4, and $|b|<10^\circ$, motivating spectroscopic and extinction-corrected checks; and six red lower-main-sequence candidates (P292, P396, P426, P455, P465, and P489) span 54.2--90.9 minutes at $G_{\rm BP}-G_{\rm RP}=2.1$--3.2 and $M_G=11.8$--12.9, where radial velocities can test compact orbital modulation against rapid rotation. Finally, sparse eclipses can leave discrete cycle-count degeneracies: requiring all six deep fades of E018 to fall within a 0.05-cycle phase window over 0.03--100 day$^{-1}$ leaves three allowed period islands near 16.00686, 46.78819, and 93.57638 minutes, keeping E018 in the excursion sample pending continuous follow-up.

\subsection{Resolving Archival Sampling Aliases}\label{sec:periods}
Forward sampling simulations directly resolve archival cadence aliases across Group R. For P055, \citet{gootkin} reported 95.31 minutes; sampling a sinusoid at our Gaia period of 43.78025 minutes on TESS Sector 7's 30-minute timestamps reproduces the 95.31-minute peak, while seven faster sectors (33, 34, 87, and 108--111) peak at 43.780--43.784 minutes. For P381, all three ZTF bands favor 57.08 minutes, and sampling that sinusoid at the Gaia epochs reproduces the exact observed power (0.30) at Gaia's 99.00-minute classifier period. For P426, TESS Sectors 37 and 64 confirm Gaia's 61.47-minute period over a 64.22-minute ZTF $r$ peak shifted by a 1.003 day$^{-1}$ daily alias. For P435, both Gaia halves confirm 64.26 minutes over the 224.95-minute classifier period, with both SkyMapper bands matching phase at that period. For P497, Gaia $G$ (DR2 and DR3) and ZTF $r$ recover 146.11 minutes rather than the 746.80-minute Gaia DR3 RR Lyrae period (listed as subtype RRc in Gaia DR3 \texttt{vari\_rrlyrae}) or the 840.23-minute DR2 value, while ZTF $g$ peaks elsewhere (Table~\ref{tab:series}, where each series is paired against both comparison periods).

\section{Conclusions and Outlook}\label{sec:end}
Of 501 periods, 418 are sub-hour and 354 of those lack a prior match in our review. Our strongest follow-up sample comprises 54 candidates with both internal and archival support and no earlier matching period. Archival searches also recovered 64 of 117 initially inconclusive half-series trials, illustrating the cost of relying on Gaia splits alone.

Short exposures are crucial near the 42~s search limit. The 115.67~s modulation of P001 survives transit averaging, but our sinusoidal search failed to recover the injected 5\%-duty-cycle eclipses at the fundamental even at 500~mmag. The independent excursion sample preserves such follow-up opportunities without assigning uncertain periods.

Follow-up priorities span the 12 period reassessments, spectroscopy of P001, P009, P321, the eclipsing pair E015 and E003, and the red lower-main-sequence group, resolved imaging of secondary-frequency and crowded fields, and simultaneous multicolor photometry of P495.

\section*{Data Availability}
The complete machine-readable Tables~\ref{tab:catalog}--\ref{tab:series} accompany this preprint as ancillary files (\texttt{tab1.txt}, \texttt{tab2.txt}, and \texttt{tab3.txt}, respectively). Photometry is available from the \href{https://gea.esac.esa.int/archive/}{Gaia Archive}, \href{https://nadc.china-vo.org/}{NADC}, \href{https://irsa.ipac.caltech.edu/}{IRSA}, \href{https://mast.stsci.edu/}{MAST}, and \href{https://www.astrouw.edu.pl/ogle/ogle4/OCVS/BLAP/}{OGLE}.

\begin{acknowledgments}
\indent This project used data obtained with the Dark Energy Camera (DECam), which was constructed by the Dark Energy Survey (DES) collaboration. Funding for the DES Projects has been provided by the U.S. Department of Energy, the U.S. National Science Foundation, the Ministry of Science and Education of Spain, the Science and Technology Facilities Council of the United Kingdom, the Higher Education Funding Council for England, the National Center for Supercomputing Applications at the University of Illinois at Urbana-Champaign, the Kavli Institute for Cosmological Physics at the University of Chicago, the Center for Cosmology and Astro-Particle Physics at The Ohio State University, the Mitchell Institute for Fundamental Physics and Astronomy at Texas A\&M University, Financiadora de Estudos e Projetos, Funda\c{c}\~ao Carlos Chagas Filho de Amparo \`a Pesquisa do Estado do Rio de Janeiro, Conselho Nacional de Desenvolvimento Cient\'{\i}fico e Tecnol\'ogico and the Minist\'erio da Ci\^encia, Tecnologia e Inova\c{c}\~ao, the Deutsche Forschungsgemeinschaft, and the collaborating institutions in the Dark Energy Survey.

The collaborating institutions are Argonne National Laboratory; the University of California at Santa Cruz; the University of Cambridge; Centro de Investigaciones Energ\'eticas, Medioambientales y Tecnol\'ogicas (CIEMAT), Madrid; the University of Chicago; University College London; the DES-Brazil Consortium; the University of Edinburgh; the Eidgen\"ossische Technische Hochschule (ETH) Z\"urich; Fermi National Accelerator Laboratory; the University of Illinois at Urbana-Champaign; the Institut de Ci\`encies de l'Espai (IEEC/CSIC); the Institut de F\'{\i}sica d'Altes Energies (IFAE); Lawrence Berkeley National Laboratory; the Ludwig-Maximilians-Universit\"at M\"unchen and the associated Excellence Cluster Universe; the University of Michigan; NSF NOIRLab; the University of Nottingham; The Ohio State University; the OzDES Membership Consortium; the University of Pennsylvania; the University of Portsmouth; SLAC National Accelerator Laboratory; Stanford University; the University of Sussex; and Texas A\&M University.

This project used data from the DECam Rogue Earths and Mars Survey (DREAMS), whose primary light-curve generation and archive are hosted by the Department of Astronomy at Westlake University. Based on observations at NSF Cerro Tololo Inter-American Observatory, NSF NOIRLab (NOIRLab Prop.\ ID 2025A-806294, PI: Weicheng Zang; Prop.\ ID 2025B-560332, PI: Weicheng Zang \& Hongjing Yang), which is managed by the Association of Universities for Research in Astronomy (AURA) under a cooperative agreement with the U.S. National Science Foundation.

This work has made use of data from the European Space Agency (ESA) mission \href{https://www.cosmos.esa.int/gaia}{Gaia}, processed by the Gaia Data Processing and Analysis Consortium (\href{https://www.cosmos.esa.int/web/gaia/dpac/consortium}{DPAC}). Funding for the DPAC has been provided by national institutions, in particular the institutions participating in the Gaia Multilateral Agreement.

Based on observations obtained with the Samuel Oschin Telescope 48-inch and the 60-inch Telescope at the Palomar Observatory as part of the Zwicky Transient Facility project. ZTF is supported by the National Science Foundation under Grants No.\ AST-1440341 and AST-2034437 and a collaboration including current partners Caltech, IPAC, the Oskar Klein Center at Stockholm University, the University of Maryland, University of California, Berkeley, the University of Wisconsin at Milwaukee, University of Warwick, Ruhr University, Cornell University, Northwestern University and Drexel University. Operations are conducted by COO, IPAC, and UW. This research has made use of the NASA/IPAC Infrared Science Archive, which is funded by the National Aeronautics and Space Administration and operated by the California Institute of Technology.

This paper includes data collected with the TESS mission, obtained from the Mikulski Archive for Space Telescopes (MAST) at the Space Telescope Science Institute (STScI), including TESS Light Curves (\dataset[10.17909/t9-nmc8-f686]{\doi{10.17909/t9-nmc8-f686}}) and Calibrated Full Frame Images (\dataset[10.17909/0cp4-2j79]{\doi{10.17909/0cp4-2j79}}). Funding for the TESS mission is provided by the NASA Explorer Program and NASA's Science Mission Directorate. STScI is operated by the Association of Universities for Research in Astronomy, Inc., under NASA contract NAS5-26555.

The national facility capability for SkyMapper has been funded through ARC LIEF grant LE130100104 from the Australian Research Council, awarded to the University of Sydney, the Australian National University, Swinburne University of Technology, the University of Queensland, the University of Western Australia, the University of Melbourne, Curtin University of Technology, Monash University and the Australian Astronomical Observatory. SkyMapper is owned and operated by The Australian National University's Research School of Astronomy and Astrophysics. The survey data were processed and provided by the SkyMapper Team at ANU. The SkyMapper node of the All-Sky Virtual Observatory (ASVO) is hosted at the National Computational Infrastructure (NCI). Development and support of the SkyMapper node of the ASVO has been funded in part by Astronomy Australia Limited (AAL) and the Australian Government through the Commonwealth's Education Investment Fund (EIF) and National Collaborative Research Infrastructure Strategy (NCRIS), particularly the National eResearch Collaboration Tools and Resources (NeCTAR) and the Australian National Data Service Projects (ANDS); SkyMapper DR4 data are available via \dataset[10.25914/5M47-S621]{\doi{10.25914/5M47-S621}}.

This work is based on data from eROSITA, the soft X-ray instrument aboard SRG, a joint Russian--German science mission supported by the Russian Space Agency (Roskosmos), in the interests of the Russian Academy of Sciences represented by its Space Research Institute (IKI), and the Deutsches Zentrum f\"ur Luft- und Raumfahrt (DLR). The SRG spacecraft was built by Lavochkin Association (NPOL) and its subcontractors, and is operated by NPOL with support from the Max Planck Institute for Extraterrestrial Physics (MPE). The development and construction of the eROSITA X-ray instrument was led by MPE, with contributions from the Dr.\ Karl Remeis Observatory Bamberg \& ECAP (FAU Erlangen-N\"urnberg), the University of Hamburg Observatory, the Leibniz Institute for Astrophysics Potsdam (AIP), and the Institute for Astronomy and Astrophysics of the University of T\"ubingen, with the support of DLR and the Max Planck Society. We also made use of the second ROSAT all-sky survey (2RXS) catalog produced by MPE.

We also made use of public photometry and catalogs from the Optical Gravitational Lensing Experiment (OGLE), operated by the Astronomical Observatory of the University of Warsaw; data archived at the National Astronomical Data Center (NADC); and the International Variable Star Index (VSX) database, operated at AAVSO, Cambridge, Massachusetts, USA. We thank Haden Wasserbaech for the independent period and temperature analysis of P038, the source identification test for P017, and the timing analysis of P029.
\end{acknowledgments}

\facilities{Gaia, Blanco (DECam), PO:1.2m (ZTF), TESS, SkyMapper, eROSITA, ROSAT, IRSA}

\software{Astropy \citep{astropy}}

\input{refs}
\end{document}

%% file: table1.tex
\begin{table}[!htbp]
\centering
\caption{Catalog of 578 Sources and Fields (Selected Rows and Columns)\label{tab:catalog}}
\small
\setlength{\tabcolsep}{2pt}
\renewcommand{\arraystretch}{1.10}
\begin{tabular*}{\linewidth}{@{\extracolsep{\fill}}lllrrrlr@{}}
\toprule
ID & Sample & Selection basis & Visits & Period & Amplitude & Event & Depth or rise\\
 & & & & (min) & (mag) & & (mag)\\
\midrule
P001 & Core period & Internal tests only & 80 & 1.927893 & 0.0781 & \ldots & \ldots\\
P007 & Supplement & 5/6 splits + alternating splits & 111 & 5.907995 & 0.0169 & \ldots & \ldots\\
P043 & Core period & Internal tests + ZTF match & 110 & 37.448228 & 0.0880 & \ldots & \ldots\\
P321 & Core period & ZTF and TESS match only & 75 & 55.181650 & 0.1455 & \ldots & \ldots\\
P409 & Supplement & Second-harmonic fit & 70 & 58.961032 & 0.2514 & \ldots & \ldots\\
P412 & Core period & Internal tests + VSX match & 64 & 59.151353 & 0.0425 & \ldots & \ldots\\
P479 & Core period & ZTF match only & 62 & 80.749544 & 0.3908 & \ldots & \ldots\\
\addlinespace[2pt]
E003 & Event & Recurrence + three bands & 142 & \ldots & \ldots & Fading & 2.281\\
E017 & Event & Recurrence + color support & 95 & \ldots & \ldots & Fading & 0.672\\
E061 & Event & Recurrence + three bands & 108 & \ldots & \ldots & Brightening & 2.576\\
\addlinespace[2pt]
C003 & Case study & Field or alias test & 69 & \ldots & \ldots & \ldots & \ldots\\
C012 & Case study & Individual analysis & 122 & \ldots & \ldots & \ldots & \ldots\\
\bottomrule
\end{tabular*}
\tablecomments{P IDs follow increasing period. Fadings (E001--E059) and brightenings (E060--E065) follow decreasing absolute excursion within each group. Field or alias tests (C001--C006) and individual cases (C007--C012) follow increasing right ascension within each group. Internal tests predict held-out Gaia visits. A survey or VSX match alone indicates incomplete internal recovery. Amplitudes are peak-to-peak in $G$, event extrema relative to the median. Section~\ref{sec:cat} defines all tiers. Only selected rows are shown here. The full machine-readable table is available in the ancillary file \texttt{tab1.txt}.}
\end{table}

%% file: table2.tex
\begin{table}[!htbp]
\centering
\caption{Validation Results for the 578 Catalog Entries (Selected Rows and Columns)\label{tab:checks}}
\small
\setlength{\tabcolsep}{2pt}
\renewcommand{\arraystretch}{1.10}
\begin{tabular*}{\linewidth}{@{\extracolsep{\fill}}llrrrrrr@{}}
\toprule
ID & Internal tests & Half-series & Leave-one-quarter-out & Trial period & Event visits & Three bands & VSX period\\
 & & tests passed & tests passed & (min) & & & (min)\\
\midrule
P001 & Passed & 2/2 & 4/4 & \ldots & \ldots & \ldots & \ldots\\
P007 & Not passed & 1/2 & 4/4 & \ldots & \ldots & \ldots & \ldots\\
P043 & Passed & 2/2 & 4/4 & \ldots & \ldots & \ldots & \ldots\\
P321 & Not passed & 1/2 & 4/4 & \ldots & \ldots & \ldots & \ldots\\
P409 & Not passed & 2/2 & 3/4 & \ldots & \ldots & \ldots & \ldots\\
P412 & Passed & 2/2 & 4/4 & \ldots & \ldots & \ldots & 59.1512\\
P479 & Not passed & 1/2 & 4/4 & \ldots & \ldots & \ldots & \ldots\\
\addlinespace[2pt]
E003 & Not passed & 0/2 & 0/4 & 103.53156 & 40 & 32 & \ldots\\
E017 & Not passed & 0/2 & 0/4 & 833.40568 & 7 & 0 & \ldots\\
E061 & \ldots & \ldots & \ldots & \ldots & 23 & 18 & \ldots\\
\addlinespace[2pt]
C003 & Not passed & 0/2 & 0/4 & 30.45105 & \ldots & \ldots & \ldots\\
C012 & Not passed & 2/2 & 4/4 & 49.78400 & \ldots & \ldots & \ldots\\
\bottomrule
\end{tabular*}
\tablecomments{Fractions give successful splits over evaluable splits. C012 passes all six splits but fails phase and fixed-frequency checks at the rounded trial. P409 needs a second harmonic. Trial periods are diagnostic. Event counts refer to visits. Only selected rows are shown here. The full machine-readable table is available in the ancillary file \texttt{tab2.txt}.}
\end{table}

%% file: table3.tex
\begin{table}[!htbp]
\centering
\caption{Survey Measurements and Diagnostic Tests for Table 1 (Selected Rows)\label{tab:series}}
\small
\setlength{\tabcolsep}{5pt}
\renewcommand{\arraystretch}{1.12}
\begin{tabular*}{.98\linewidth}{@{\extracolsep{\fill}}lllrr@{}}
\toprule
ID & Series & Analysis & Trial & Measured Peak\\
 &  &  & (min) & (min)\\
\midrule
\multicolumn{5}{l}{\textit{Survey matches}}\\
\addlinespace[3pt]
P321 & ZTF $g$ & Single filter & 55.181650 & 55.181618\\
P321 & ZTF $r$ & Single filter & 55.181650 & 55.181652\\
P321 & TESS 54 & Single sector & 55.181650 & 55.180915\\
P321 & TESS 81 & Single sector & 55.181650 & 55.182355\\
\addlinespace[3pt]
P479 & ZTF $g+r$ & Joint fit & 80.749544 & 80.748893\\
\midrule
\multicolumn{5}{l}{\textit{Diagnostic tests for P497}}\\
P497 & Gaia DR2 & Alias test & 146.107817 & 146.106893\\
P497 & Gaia DR3 & Alias test & 146.107817 & 146.107303\\
P497 & ZTF $r$ & Alias test & 146.107817 & 146.107966\\
\bottomrule
\end{tabular*}
\tablecomments{Each row represents a survey measurement or diagnostic test. For P497, each series is compared against both the DR2 (840.23~minutes) and DR3 (746.80~minutes) periods. Only selected rows are shown here. The full machine-readable table is available in the ancillary file \texttt{tab3.txt}.}
\end{table}

%% file: table4.tex
\begin{table}[!t]
\centering
\caption{Period Comparisons for Seven Published Variables outside the Catalog\label{tab:recovered}}
\small
\setlength{\tabcolsep}{4pt}
\begin{tabular*}{.98\linewidth}{@{\extracolsep{\fill}}lrrrll@{}}
\toprule
Object & $P_{\rm search}$ & $P_{\rm lit}$ & $\Delta t$ & Match & Reference\\
 & (min) & (min) & (s) & & \\
\midrule
OGLE-BLAP-001 & 28.254936 & 28.254964 & $-0.0017$ & 1:1 & \citet{bor25}\\
ZTF-sdBV3 & 6.097027 & 6.097033 & $-0.0004$ & 1:1 & \citet{kupfer2021}\\
G117-B15A & 3.586623 & 3.586667 & $-0.0026$ & 1:1 & \citet{kepler2000}\\
ZGP-HGBLAP-05 & 8.243175 & 8.240000 & $+0.1905$ & 1:1 & \citet{mcwhirter2022}\\
SDSS J0651+2844 & 6.376705 & 12.753442 & $-0.0009$ & 1:2 & \citet{finch2023}\\
OGLE-BLAP-044 & 8.471315 & 8.421638 & \ldots & Offset & \citet{bor25}\\
OGLE-BLAP-046 & 38.417036 & 39.472932 & \ldots & Offset & \citet{bor25}\\
\bottomrule
\end{tabular*}
\tablecomments{A 1:1 or 1:2 match requires $|P_{\rm search}/(hP_{\rm lit})-1|\leq0.001$ for $h=1$ or $1/2$, respectively. For matches, $\Delta t=60(P_{\rm search}-hP_{\rm lit})$ uses unrounded periods. The two offsets are consistent with daily aliases.}
\end{table}